# Contrast-Free Phase-Resolved Ultrasound Imaging of Myocardial Microvasculature in the Beating Heart

Lijie Huang [1,†], Shuyang Lu [2,†], Jingyi Yin [1], Tao Wu [1], Jingke Zhang [1], U-Wai Lok [1], Ryan DeRuiter [1], Yanzhe Zhao [1], Kaipeng Ji [1], Ieng Lam Lei [2], Shigao Chen [1], Paul Tang [2,*],and Chengwu Huang [1,*]

**1** Department of Radiology, Mayo Clinic, Rochester, MN, USA

**2** Department of Cardiovascular Surgery, Mayo Clinic, Rochester, MN, USA

† These authors contributed equally to this work.

*Corresponding authors: Paul Tang (Tang.Paul2@mayo.edu); Chengwu Huang (Huang.Chengwu@mayo.edu)

## Abstract

Intramyocardial microvascular flow changes dynamically throughout the cardiac cycle, yet direct visualization of these phase-dependent changes in the beating heart remains difficult because of the submillimeter vascular scale and rapid myocardial motion. Here, we developed phase-resolved myocardial microvascular imaging (PR-MMI), a contrast-free ultrafast ultrasound approach that increases sensitivity to weak microvascular flow while preserving cardiac-phase information. PR-MMI visualized dynamic changes in intramyocardial microvascular morphology and hemodynamics throughout the cardiac cycle in a beating Langendorff-perfused porcine heart. Across nine Langendorff-perfused hearts, systolic-diastolic comparisons revealed phase-dependent changes and a marked reversal in dominant flow direction. Quantitative microvascular metrics were positively associated with independently measured coronary flow ($r = 0.770–0.924$) and were repeatable across consecutive acquisitions. PR-MMI also demonstrated phase-resolved myocardial microvascular imaging in an open-chest in vivo porcine heart. These findings support the potential of PR-MMI for investigating dynamic myocardial microvascular function and dysfunction in cardiovascular disease.

Keywords: myocardial microvasculature; ultrafast ultrasound; contrast-free imaging; phase-resolved imaging; coronary microcirculation; beating heart

# Introduction

Coronary microcirculation regulates myocardial blood flow to meet local metabolic demand, and its dysfunction is implicated in ischemia, adverse remodeling, and heart failure in many cardiovascular diseases [1,2]. Coronary microvascular flow changes substantially across the cardiac cycle: myocardial contraction compresses intramyocardial vessels during systole, whereas relaxation relieves this compression and facilitates diastolic perfusion [3]. Yet direct observation of these phase-dependent changes in the beating heart remains difficult because intramyocardial vessels are typically only hundreds of micrometers or smaller in diameter, blood-flow signals are weak, and the myocardium undergoes rapid motion and deformation [4,5]. Phase-resolved visualization of the myocardial microvascular network and blood-flow dynamics could therefore provide a more complete view of microcirculatory regulation than static perfusion maps or microvascular measurements confined to a single cardiac phase.

Positron emission tomography (PET), cardiovascular magnetic resonance (MRI), and computed tomography (CT) can quantify myocardial perfusion or regional myocardial blood flow, but they do not directly resolve how the intramyocardial microvascular network changes throughout the cardiac cycle [6,7]. Ultrasound localization microscopy (ULM) has extended ultrasound imaging to the microvascular scale [8], enabling high-resolution myocardial microvascular imaging [5] and transthoracic visualization in patients [9]. However, ULM relies on exogenous microbubble contrast agents and reconstructs microvascular networks through temporal accumulation of microbubble localizations and trajectories, which can limit phase-resolved reconstruction of the myocardial microvasculature throughout the cardiac cycle in the rapidly moving heart [5,9]. In contrast, ultrafast Doppler imaging directly detects blood-flow signals without the need for exogenous contrast agents [10-12], providing a contrast-free and noninvasive ultrasound approach for coronary microvascular imaging [13]. Although previous studies have leveraged repeated cardiac cycles to improve coronary flow detection [14-16], phase-resolved visualization of the myocardial microvasculature and directional flow throughout the cardiac cycle remains challenging.

Ultrafast Doppler imaging leverages high-frame-rate ultrasound acquisition to collect a large number of consecutive frames within a short period, forming a data ensemble whose spatiotemporal information is used to separate weak blood-flow signals from much stronger signals from surrounding tissue. A shorter data ensemble better preserves rapid changes in microvascular flow across the cardiac cycle but provides less data for reliable flow extraction, whereas a longer ensemble can improve flow sensitivity but is more affected by myocardial motion and increasingly mixes signals from different cardiac phases [17-19]. To better balance these competing requirements, we developed an ultrasound phase-resolved myocardial microvascular imaging (PR-MMI). At its core, PR-MMI combines consecutive ultrasound frames from corresponding cardiac phases across repeated cardiac cycles, increasing the data available for weak-flow detection while preserving distinctions between cardiac phases and the temporal continuity for robust estimation of microvascular blood-flow speed and direction. PR-MMI further integrates multiple complementary processing strategies to improve the detection of weak microvascular signals without the need for contrast agents and reduce spatial misalignment across cardiac cycles [20-22]. Together, these elements enable contrast-free, phase-resolved imaging of myocardial microvascular morphology, blood-flow speed and flow direction using ultrasound throughout the cardiac cycle in the beating heart.

We evaluated PR-MMI in a cohort of nine Langendorff-perfused porcine hearts to establish its capability for highly sensitive, phase-resolved imaging of the intramyocardial microvasculature and to determine whether PR-MMI provides physiologically relevant information across hearts with different perfusion states. We characterized the ability of PR-MMI to visualize dynamic phase-dependent changes in myocardial microvascular morphology, vascularity and dominant blood flow direction across the cardiac cycle. We then tested whether quantitative PR-MMI-based microvascular measures reflected underlying coronary flow across the cohort by evaluating the associations with coronary flow measured by Langendorff flowmeter and assessed the repeatability of these measures across consecutive acquisitions. Finally, we evaluated the feasibility of PR-MMI in an open-chest in vivo porcine model. Together, these findings establish PR-MMI as a contrast-free approach that combines phase-resolved microvascular imaging with physiologically relevant perfusion assessment and preclinical in vivo feasibility, supporting its potential for investigating myocardial microvascular function and its alteration in coronary microvascular disease.

# Results

## PR-MMI reveals phase-resolved myocardial microvascular dynamics in an isolated beating heart

We first evaluated the ability of PR-MMI to visualize myocardial microvascular morphology and directional blood flow throughout the cardiac cycle in a Langendorff-perfused isolated beating porcine heart. Ultrafast ultrasound data were acquired over 4.8 s in a central short-axis (SC) view, spanning seven cardiac cycles. Using one cardiac cycle as the reference, PR-MMI reconstructed

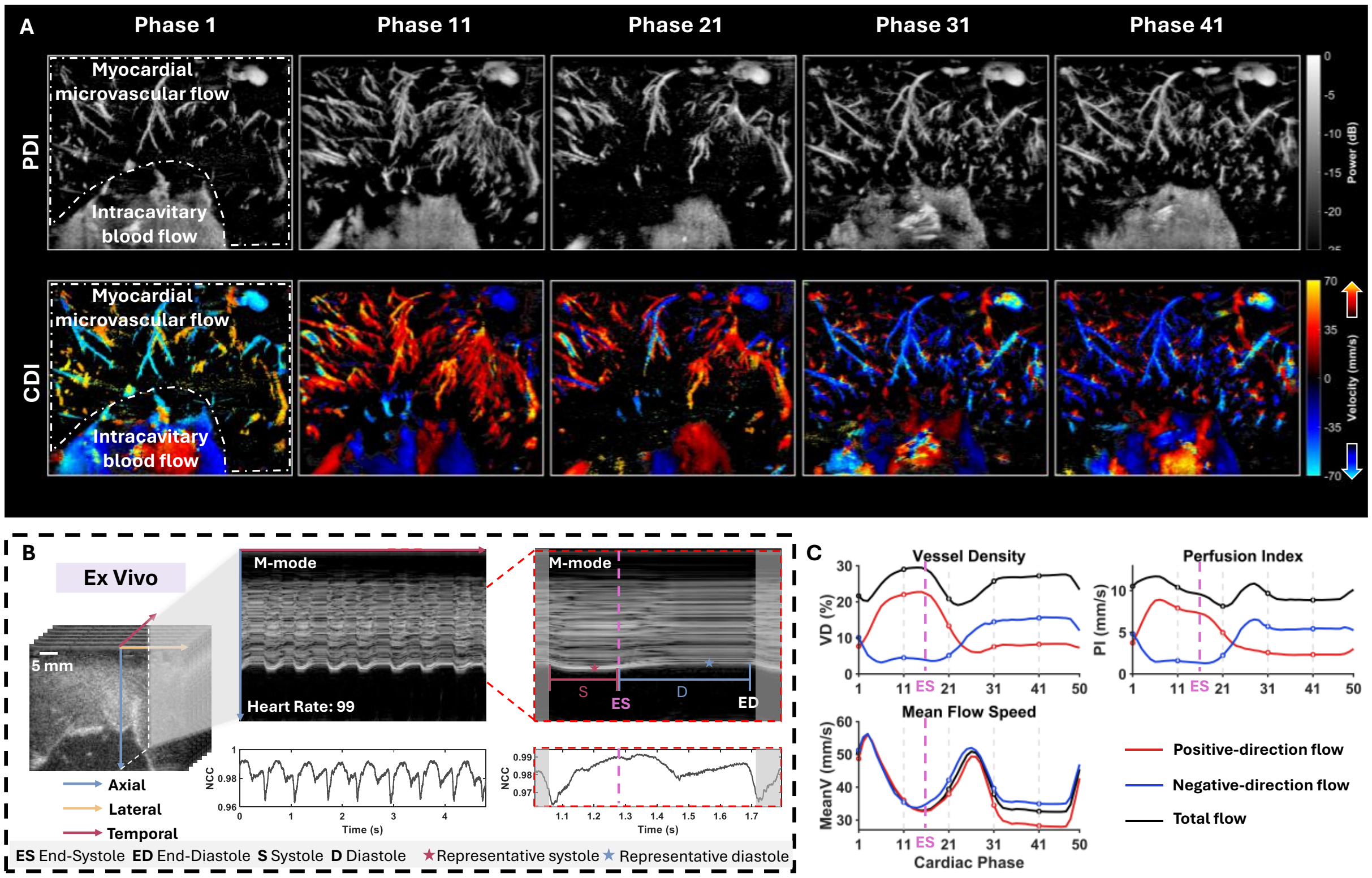

Fig. 1. **PR-MMI resolves phase-dependent myocardial microvascular patterns in an isolated beating heart.** **(A)** Representative phase-resolved power Doppler imaging (PDI, top) and color Doppler imaging (CDI, bottom) from a central short-axis (SC) view acquisition in a Langendorff-perfused porcine heart at phases 1, 11, 21, 31, and 41 of a 50-phase cardiac-cycle reconstruction. PDI is displayed from -25 to 0 dB. CDI encodes flow velocity from -70 to 70 mm/s, with warm colors indicating flow toward the transducer and cool colors indicating flow away from the transducer. **(B)** Imaging field-of-view (FOV) and image-based cardiac-phase identification. The axial-temporal M-mode image and inter-frame NCC trace show repeated cardiac cycles at a heart rate of 99 beats/min. The enlarged M-mode illustrates representative systolic and diastolic periods and end-systolic (ES) and end-diastolic (ED) landmarks. **(C)** Phase-resolved changes in quantitative indices derived from the ultrasound myocardial microvascular images, including vessel density (VD), mean flow speed (MeanV), and perfusion index (PI). Black curves denote quantitative metrics of total blood flow varying within one cardiac cycle, red curves denote metrics of positive flow components (predominantly corresponding to intramyocardial flow from the endocardium toward the epicardium in this imaging view) and blue curves denote quantifications of negative flow components (predominantly corresponding to flow from the epicardium toward the endocardium). Circle symbols in (C) identify the representative phases shown in (A).

50 equally spaced phases across the cardiac cycle by aggregating data from repeated cycles. Representative myocardial microvascular power Doppler imaging (PDI) and color Doppler imaging (CDI) images at five cardiac phases spanning the cardiac cycle are shown in Fig. 1A, with the full phase-resolved reconstruction provided in Supplementary Video S1. The microvascular images revealed intramyocardial vascular networks throughout the cardiac cycle, with marked changes in their spatial distribution and flow direction. Positive flow (indicated by warm color in CDI), corresponding to flow toward the transducer, predominated during systole (Phase 11 in Fig. 1A), whereas negative flow (indicated by cool color), corresponding to flow away from the transducer, became dominant during diastole (Phase 31 and 41 in Fig. 1A).

Image-derived M-mode and inter-frame normalized cross-correlation (NCC) delineated successive cardiac cycles (Fig. 1B). Phase-resolved quantification revealed a clear systole-to-diastole transition in the dominant flow direction (Fig. 1C). As shown in the VD and PI panels of Fig. 1C, positive-direction VD and PI (red lines) predominated before the end-systolic (ES) phase indicated by the purple dashed lines, whereas negative-direction VD and PI (blue lines) predominated during diastole after ES. In this imaging view, positive flow was directed predominantly from the endocardium toward the epicardium, whereas negative flow was directed predominantly from the epicardium toward the endocardium. Total VD and PI (black lines) also varied across the cardiac cycle. In contrast, positive- and negative-direction MeanV showed similar temporal patterns and comparable values across the cardiac cycle.

## PR-MMI visualizes phase-resolved myocardial microvascular flow in vivo

We next evaluated the in vivo feasibility of PR-MMI in one open-chest porcine heart with intact circulation. Phase-resolved PDI and CDI at five representative phases spanning systole and diastole are shown in Fig. 2A. Qualitatively, the phase-resolved CDI showed a clear change in the dominant flow direction from systole phases 11 and 21 to diastole phase 31 (Fig. 2A), consistent with the ex vivo observations (Fig. 1A). Intramyocardial vessels remained clearly visible throughout the cardiac cycle despite stronger cardiac motion in vivo, as further demonstrated in Supplementary Video S2.

Image-derived M-mode and inter-frame NCC delineated successive cardiac cycles (Fig. 2B). A cardiologist annotated the major phases of contraction, ejection, relaxation, and filling based on changes in ventricular-cavity size observed in the M-mode image.

Phase-resolved quantification further demonstrated a clear systole-to-diastole change in the dominant flow direction (Fig. 2C). In the VD and PI panels of Fig. 2C, positive-direction VD and PI (red lines) were highest before the ES phase indicated by the purple dashed line and declined thereafter, whereas negative-direction VD and PI (blue lines) increased after ES and reached higher levels during diastole. Total VD and PI also varied across the cardiac cycle (black lines), with prominent maxima near late systole, consistent with the ex vivo observations. In the MeanV panel of Fig. 2C, MeanV followed a different temporal pattern, reaching its lowest values during stable systole and increasing during early diastole, while the positive- and negative-direction flow showed similar trends. These findings demonstrate the feasibility of PR-MMI for phase-resolved visualization of myocardial microvascular morphology and directional flow throughout the cardiac cycle in vivo.

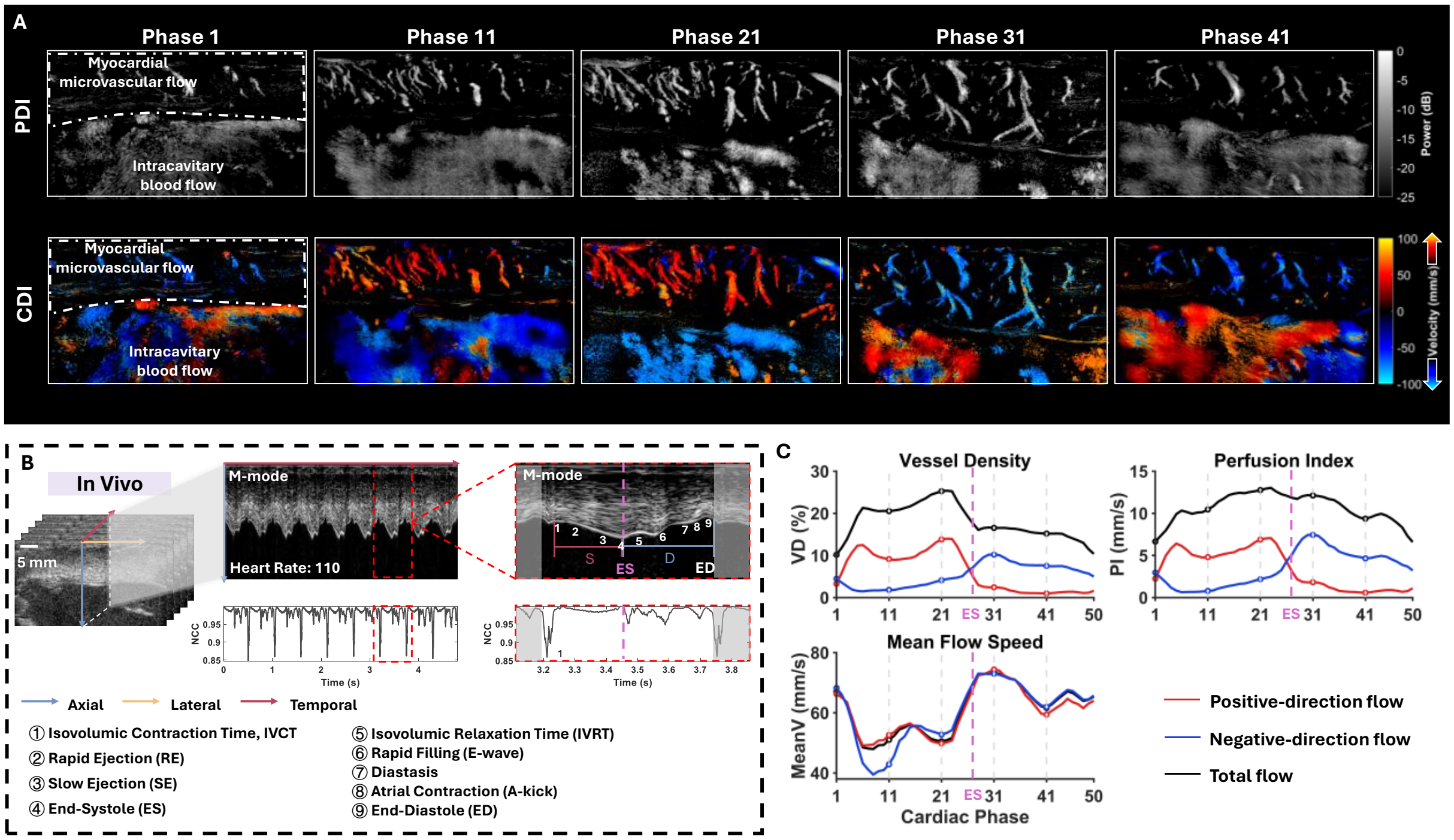

**Fig. 2. In vivo PR-MMI resolves phase-dependent myocardial microvascular patterns in an open-chest porcine heart.** **(A)** Representative phase-resolved PDI (top) and CDI (bottom) from an open-chest porcine heart at phases 1, 11, 21, 31, and 41. PDI is displayed from -25 to 0 dB, and CDI encodes velocity from -100 to 100 mm/s. Warm and cool colors indicate flow toward and away from the transducer, respectively. **(B)** Imaging FOV, M-mode tissue motion, and inter-frame NCC used for image-based cardiac-cycle identification. The heart rate is 110 beats/min. The enlarged M-mode image indicates representative cardiac phases across the cardiac cycle. **(C)** Phase-resolved VD, MeanV, and PI over the reconstructed cardiac cycle. Black, red, and blue curves denote total, positive-direction, and negative-direction blood flow measurements, respectively.

## PR-MMI reflects perfusion and systolic–diastolic flow differences across hearts

We next examined whether PR-MMI measurements reflected flowmeter-recorded Langendorff coronary flow across nine isolated hearts. Representative hearts spanning the observed range of coronary flow showed progressively more detectable microvasculature with increasing coronary flow in both systole and diastole (Fig. 3, A and B). Across perfusion levels, the same phase-dependent directional microvascular flow pattern was observed, with positive flow (primarily flow from the endocardium toward the epicardium) predominating during systole and negative flow (primarily flow from the epicardium toward the endocardium) during diastole.

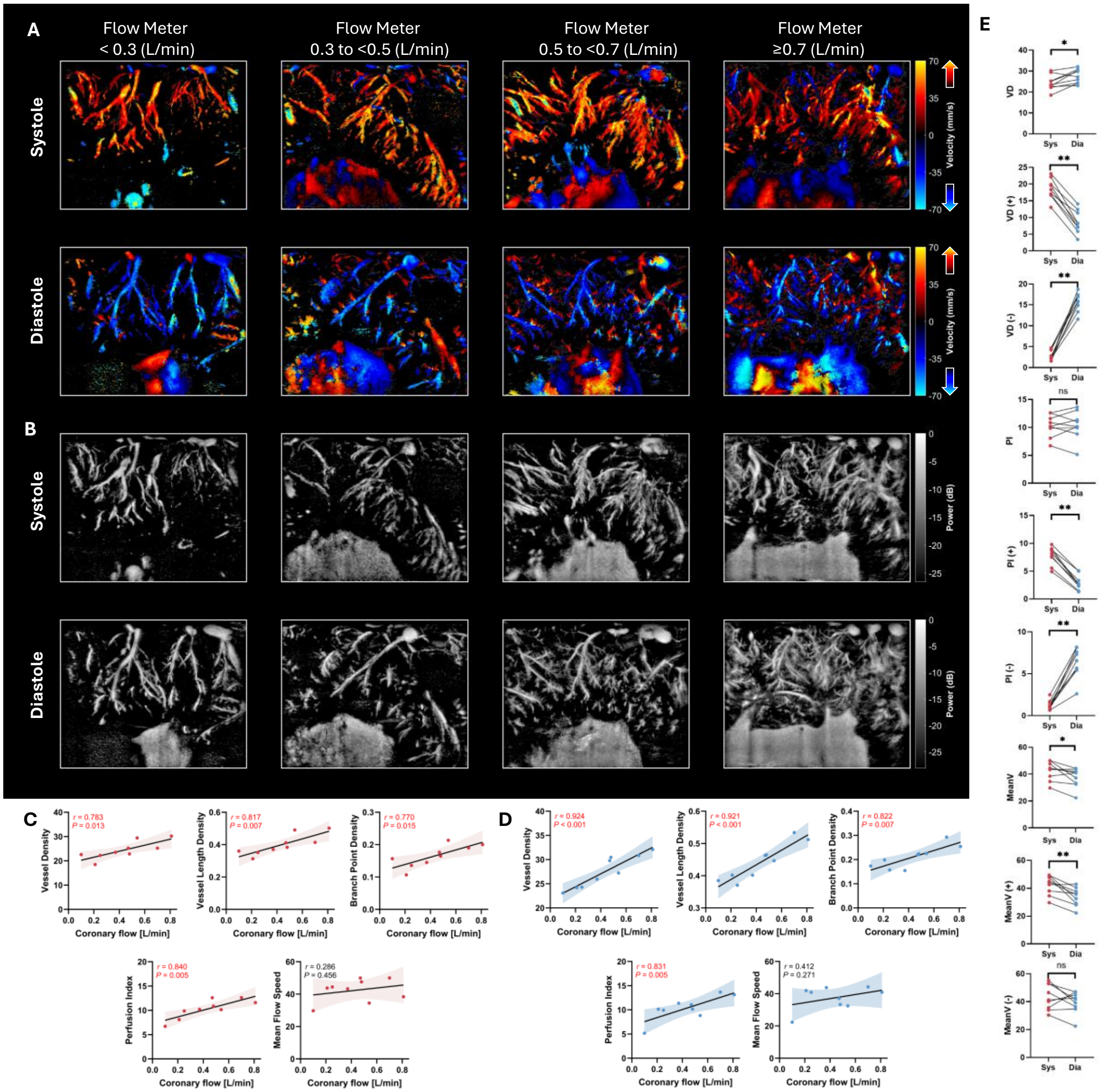

**Fig. 3. PR-MMI-derived microvascular metrics reflect Langendorff coronary flow and distinguish systolic and diastolic flow states. (A and B)** Representative CDI (A) and PDI (B) from isolated hearts spanning four ranges of Langendorff coronary flow, shown at representative systolic and diastolic phases. **(C and D)** Associations between flowmeter-recorded coronary flow and PR-MMI-derived vessel density (VD), vessel length density (VLD), branch-point density (BPD), perfusion index (PI), and mean flow speed (MeanV) in representative systolic (C) and diastolic (D) phases of the SC imaging plane. Each point represents one heart ($n = 9$). Black lines show ordinary least-squares fits and shaded regions indicate 95% confidence bands. Pearson correlation coefficients $r$ and two-sided $P$ values are shown in each panel. **(E)** Paired systolic and diastolic comparisons of total and direction-resolved VD, MeanV, and PI in the same nine hearts. Lines connect measurements from the same heart. Differences were evaluated using two-sided exact Wilcoxon signed-rank tests. $* P < 0.05$, $** P < 0.01$; $ns$, not significant. Positive and negative flow components denote flow toward and away from the transducer, respectively.

Across the nine hearts, flowmeter-measured coronary flow was significantly associated with several PR-MMI-derived microvascular metrics in the SC view (Fig. 3, C and D). VD, vessel length density (VLD; total detected vessel length per unit myocardial area), BPD, and PI all increased as coronary flow increased during both systole and diastole, whereas MeanV showed no significant relationship with perfusion. The strongest relationships were observed for VD and VLD, particularly during diastole (VD, $r = 0.924$; VLD, $r = 0.921$; both $P < 0.001$). Together, these findings suggest that higher coronary flow was associated with greater detectable microvascular density and branching rather than with higher mean flow speed. Complete statistical results are provided in Supplementary Table S3.

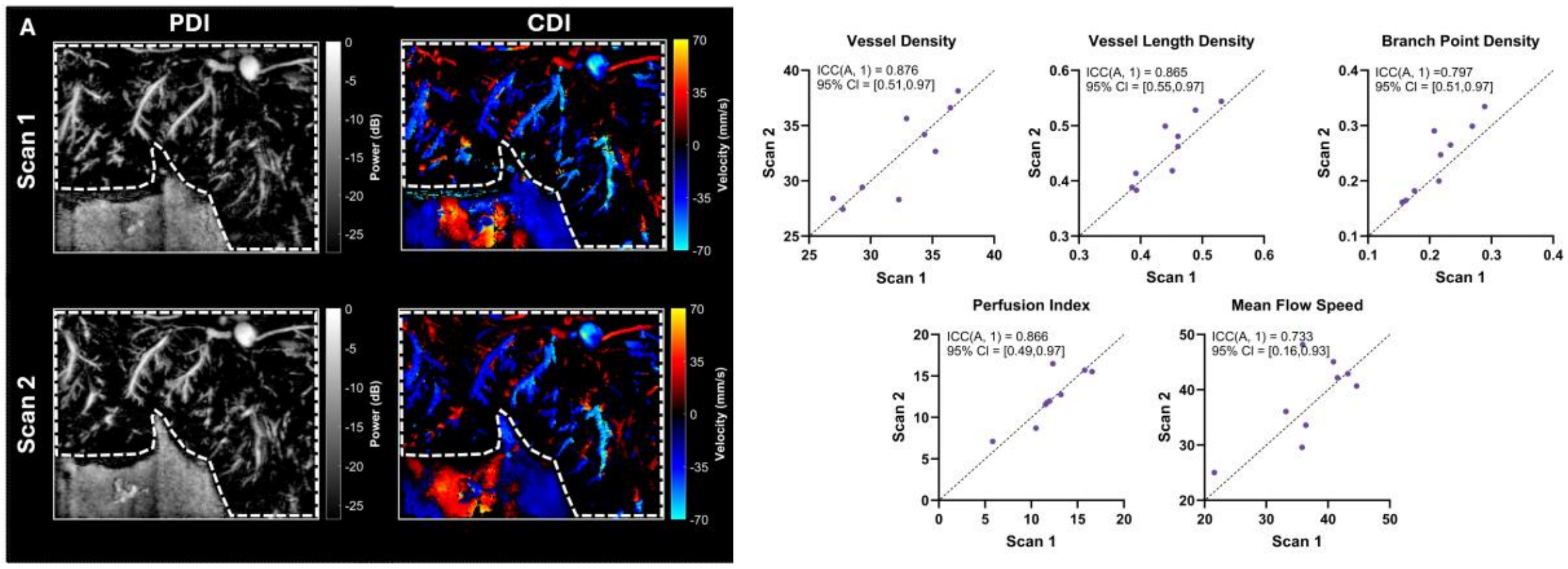

**Fig. 4. Repeatability of PR-MMI-derived myocardial microvascular measurements.** **(A)** Representative PDI and CDI from two consecutive SC-view acquisitions in the same isolated heart. Dashed contours indicate the myocardial regions-of-interest (ROIs) used for quantification. **(B)** Scan-to-scan agreement for vessel density (VD), vessel length density (VLD), branch-point density (BPD), perfusion index (PI), and mean flow speed (MeanV) across nine isolated hearts. Each point represents quantitative measurement from one heart. Dashed diagonal lines indicate identity. Repeatability was quantified using two-way mixed-effects, absolute-agreement, single-measure intraclass correlation coefficient [ICC(A,1)]; ICC values and 95% confidence intervals are shown in each panel.

Similar systolic–diastolic directional microvascular flow patterns were observed in two additional long-axis imaging views: one aligned with the left anterior descending (LAD) coronary artery, and one aligned with the left ventricular (LV) long axis (Supplementary Fig. S1). Associations with perfusion were also observed in the LV view but were weaker and less consistent in the LAD view (Supplementary Fig. S2 and Supplementary Tables S4 and S5).

Paired comparisons of quantitative metrics between systolic and diastolic phases within the same nine hearts are shown in Fig. 3E. Total VD was higher during diastole than during systole ($P = 0.0273$). In contrast, positive-direction VD was higher during systole, whereas negative-direction VD was higher during diastole (both $P = 0.0039$). MeanV showed a different pattern, with total and positive-direction MeanV higher during systole ($P = 0.0391$ and $P = 0.0078$, respectively), whereas negative-direction MeanV did not differ significantly between phases ($P = 0.3594$). Notably, total PI did not differ between systole and diastole ($P = 0.9102$). However, positive-direction PI was higher during systole, whereas negative-direction PI was higher during diastole (both $P = 0.0039$). Thus, total PI showed no significant systolic–diastolic difference, whereas directional PI revealed marked phase-dependent differences that were not reflected in the nondirectional measurement alone.

## PR-MMI measurements are repeatable across consecutive acquisitions

We assessed short-term repeatability using two consecutive SC-view acquisitions from the same nine isolated beating hearts, with the transducer maintained in the same imaging position between acquisitions. A representative diastolic phase was selected from each acquisition based on the M-mode image, and the same myocardial region-of-interest (ROI) was used for quantitative comparison. Representative PDI and CDI images showed similar microvascular and directional-flow patterns between acquisitions (Fig. 4A). Across hearts, the major PR-MMI metrics showed good scan-to-scan agreement (Fig. 4B). Intraclass correlation coefficients (ICCs) were 0.876 for VD, 0.865 for VLD, 0.797 for BPD, 0.866 for PI, and 0.733 for MeanV. Complete repeatability results, including 95% confidence intervals and direction-resolved measurements, are provided in Supplementary Table S6.

## Data processing components make complementary contributions to PR-MMI

PR-MMI relies on several key data processing steps designed to address the challenges in myocardial microvascular imaging in beating hearts, including local singular value decomposition (local SVD) clutter filtering, phase-matched aggregation of data across cardiac cycles, coherence-based suppression of noise/artifacts, and inter-cycle motion correction (detailed in Methods). We assessed how these major data processing steps affected PR-MMI performance in one representative ex vivo beating heart (Fig. 5C and Table 1). Five processing configurations were compared. Starting from global singular value decomposition clutter filtering as benchmark (Global SVD, Configuration A0), the processing pipeline sequentially added spatially local SVD clutter filtering (Local SVD, Configuration A1), phase-matched aggregation of data across repeated cardiac cycles (Aggregation, Configuration A2), coherence-based suppression of incoherent artifacts and noise (Coherence, Configuration A3), and motion correction between cardiac cycles to reduce spatial misalignment (MOCO, Configuration A4). The same vessel and background regions in the microvascular images of representative systolic and diastolic phases were used for quantitative performance comparisons (Figs. 5A and 5B).

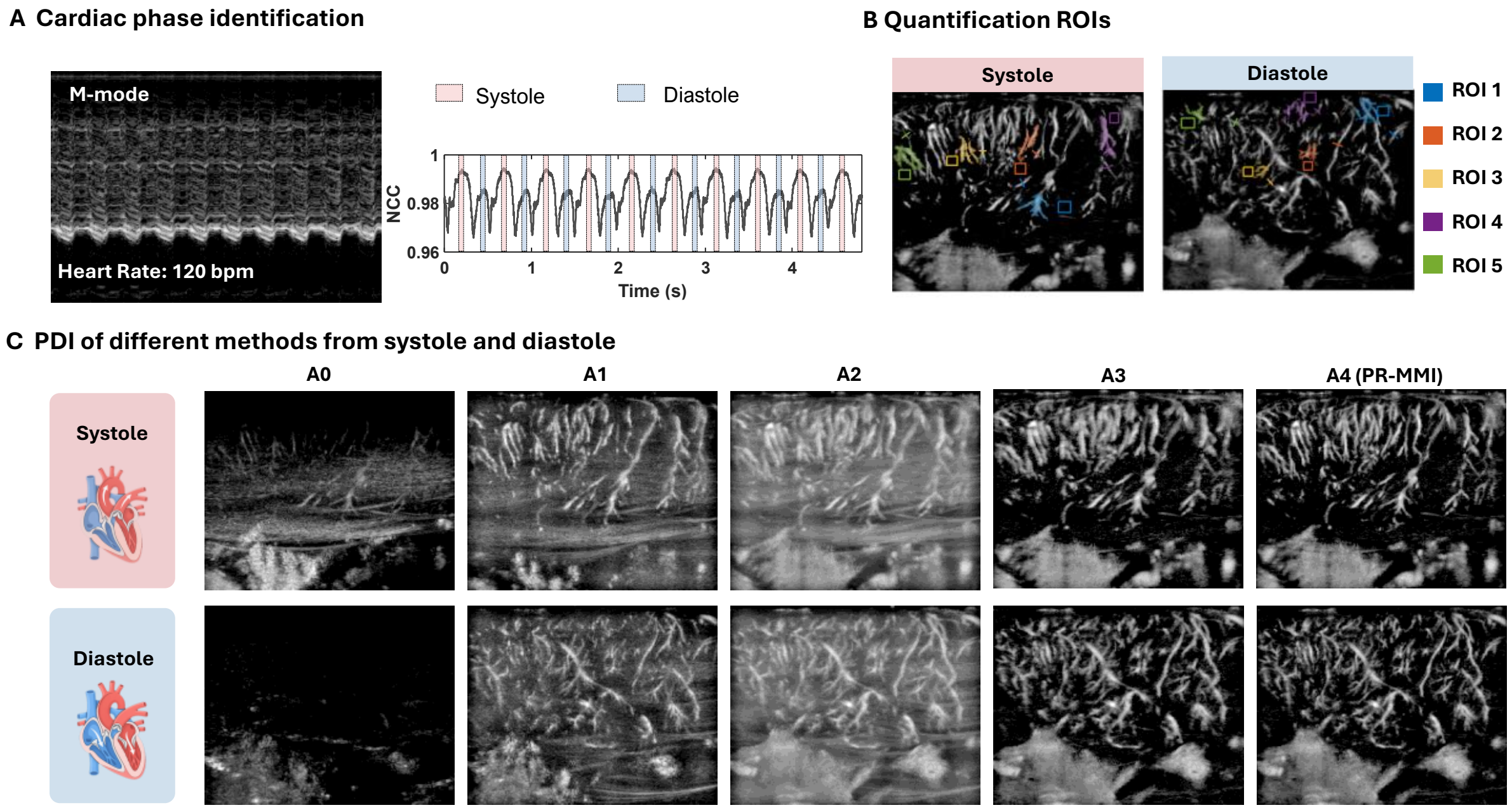

**Fig. 5. Progressive component analysis of the PR-MMI processing pipeline.** **(A)** Representative cardiac-phase identification using M-mode tissue motion and inter-frame NCC, with systolic and diastolic phases selected from an isolated heart recording (~120 beats/min). **(B)** Five spatially matched ROIs were selected for CNR, background noise power, and FWHM measurements. **(C)** Representative systolic (top) and diastolic (bottom) PDI images across 5 processing configurations: A0, global SVD; A1, local SVD; A2, addition of inter-cycle data aggregation to A1; A3, addition of inter-angle coherence enhancement to A2; and A4 (PR-MMI), addition of rigid motion correction to A3. Quantitative results are summarized in Table 1.

Replacing global SVD with local SVD markedly improved detection of weak vascular signals (Fig. 5C, A0 to A1). Phase-matched data aggregation across cardiac cycles further enhanced the continuity and visibility of weak microvasculature (Fig. 5C, A1 to A2), whereas inter-angle coherence weighting produced a substantial improvement in vessel–background contrast (Fig. 5C, A2 to A3). Adding motion correction further increased vessel contrast and reduced vessel blurring (Fig. 5C, A3 to A4). With all key processing steps incorporated, the PR-MMI achieved the highest contrast-to-noise ratio (CNR), the lowest background noise power, and the smallest full width at half maximum (FWHM) in both systole and diastole (Table 1).

**Table 1. Ablation analysis of the PR-MMI processing pipeline.** Quantitative performance of five processing configurations (A0–A4) was evaluated separately during systole and diastole using CNR, background noise power, and FWHM. Data are means ± SD.

| ID | Global SVD | Local SVD | Aggregation | Coherence | MOCO | Systole | | | Diastole | | |
| --- | --- | --- | --- | --- | --- | --- | --- | --- | --- | --- | --- |
| | | | | | | **CNR (dB)** | **Noise Power (dB)** | **FWHM (mm)** | **CNR (dB)** | **Noise Power (dB)** | **FWHM (mm)** |
| A0 | ✓ | – | – | – | – | −5.27 ± 9.24 | −35.86 ± 8.19 | 0.495 ± 0.351 | 0.01 ± 29.55 | −28.94 ± 9.54 | 0.618 ± 0.423 |
| A1 | – | ✓ | – | – | – | 19.29 ± 8.85 | −24.28 ± 2.71 | 0.438 ± 0.087 | 25.50 ± 8.48 | −22.27 ± 2.52 | 0.391 ± 0.080 |
| A2 | – | ✓ | ✓ | – | – | 21.56 ± 5.45 | −20.90 ± 2.86 | 0.591 ± 0.114 | 22.77 ± 5.78 | −18.25 ± 1.82 | 0.582 ± 0.157 |
| A3 | – | ✓ | ✓ | ✓ | – | 27.56 ± 6.93 | −34.81 ± 1.96 | 0.403 ± 0.078 | 33.76 ± 2.96 | −32.45 ± 1.20 | 0.453 ± 0.085 |
| **A4** | – | ✓ | ✓ | ✓ | ✓ | **30.37 ± 5.13** | **−36.41 ± 1.69** | **0.347 ± 0.055** | **35.12 ± 3.62** | **−33.48 ± 1.78** | **0.380 ± 0.048** |

Global SVD: global singular value decomposition; Local SVD: local singular value decomposition; Aggregation: phase-matched data aggregation; Coherence: inter-angle coherence-based noise/artifacts suppression; MOCO: inter-cycle motion correction.

Using the complete PR-MMI pipeline, we further characterized the width of isolated vessels in an ex vivo heart (Supplementary Fig. S3). Across eight transverse profiles measured during systole and diastole, the mean FWHM was $0.246 \pm 0.030$ mm, ranging from 0.204 to 0.285 mm. These measurements indicate that PR-MMI can depict submillimeter vascular features with widths approaching 0.2 mm across cardiac phases.

# Discussion

PR-MMI enables contrast-free, phase-resolved imaging of myocardial microvascular morphology and hemodynamics in both isolated beating porcine hearts and an open-chest porcine heart in vivo, allowing reconstruction of dynamic microvascular patterns across the cardiac cycle. Across nine isolated beating hearts, systolic–diastolic comparisons revealed consistent phase-dependent differences in PR-MMI metrics, most prominently in the directional components of VD and PI. Positive-direction components predominate during systole, whereas negative-direction components predominate during diastole, indicating a phase-dependent change in the dominant microvascular flow direction. Several PR-MMI metrics were also significantly associated with Langendorff coronary flow across hearts. Together, these findings indicate that myocardial microvascular morphology and flow hemodynamics exhibit clear cardiac-phase dependence and support the potential of PR-MMI for characterizing dynamic myocardial microvascular pathophysiology.

The phase-dependent microvascular morphology and hemodynamics observed with PR-MMI are consistent with the known phasic behavior of the coronary circulation. In this study, positive flow was generally directed from the endocardial side toward the epicardial surface, whereas negative flow predominantly represented the opposite transmural direction. Classical studies of coronary hemodynamics have shown that coronary arterial inflow is predominantly diastolic, whereas venous outflow is more prominent during systole [23-25]. Previous studies have also shown that intramyocardial vessels are compressed during systole and that their geometry changes across the cardiac cycle [26,27]. The predominance of positive-direction signals during systole and negative-direction signals during diastole observed with PR-MMI is therefore consistent with these established phasic characteristics of the coronary circulation. Although PR-MMI does not directly distinguish arteries from veins, its directional information can still characterize the predominant transmural flow pattern and its variation with cardiac phase.

Direction-resolved PR-MMI provides complementary information that is not available from total-flow measurements alone. For PI, positive- and negative-direction PI showed significant but opposing systolic–diastolic differences, whereas total PI showed no significant difference between the two phases (Fig. 3E). This finding indicates that opposing directional contributions can offset one another when combined into a nondirectional metric, thereby reducing the phase dependence in the corresponding nondirectional metric.

The association between PR-MMI microvascular metrics and independently measured coronary flow across the Langendorff-perfused beating hearts demonstrated the potential of PR-MMI in evaluation of myocardial perfusion. In the SC imaging view, VD, VLD, BPD, and PI increased with flowmeter-measured coronary flow during both systole and diastole, whereas MeanV was not significantly associated with coronary flow. These results suggest that increases in coronary flow may be reflected more in the changes of microvascular density, organization, and participation of flow-carrying microvascular pathways than in an increase in flow velocity within already visible vessels.

PR-MMI occupies a complementary position among existing approaches to myocardial perfusion and microvascular imaging. PET, MRI, and CT primarily provide quantitative information on myocardial blood flow and tissue-level perfusion [6,7]. ULM has extended ultrasound imaging to the microvascular scale and enabled multiphase flow imaging [9], and transthoracic visualization in patients [5], but relies on exogenous microbubble contrast agents and typically requires prolonged data acquisition to accumulate sufficient microbubble localizations and tracks. Contrast-free ultrafast Doppler approaches have also enabled coronary flow imaging across multiple cardiac phases without exogenous contrast agents [13-15]. PR-MMI further extends these approaches by providing contrast-free, phase-resolved imaging of myocardial microvascular morphology together with direction-resolved hemodynamic information, enabling dynamic characterization of the myocardial microcirculation across the cardiac cycle. Data processing component analysis further supported PR-MMI as an integrated framework, with different processing stages making complementary contributions to vascular signal detection, noise and artifact suppression, and motion compensation, collectively leading to the robust myocardial microvascular imaging performance. The observed short-term repeatability supports the stability of PR-MMI measurements across consecutive acquisitions, while the open-chest experiment shows the feasibility of phase-resolved myocardial microvascular imaging in vivo.

Several limitations of the present study should be considered. The sample size was limited, with the ex vivo analysis including nine hearts and in vivo feasibility evaluated in a single open-chest animal. Although PR-MMI provides phase-resolved reconstruction of myocardial microvascular morphology and hemodynamics across the cardiac cycle and visualizes the transition between systolic and diastolic states, the cohort-level physiological analysis was limited to systole and diastole and therefore did not systematically quantify continuous changes across intermediate cardiac phases. The Langendorff preparation enabled controlled comparison with coronary flow but does not reproduce normal ventricular loading, respiratory coupling, or neurohumoral regulation. Furthermore, the flowmeter provided a global coronary flow reference rather than a direct measurement of local microvascular perfusion. Methodologically, because CDI estimates blood-flow velocity along the ultrasound beam, PR-MMI currently measures only the axial component of flow velocity. Consequently, polarity in CDI depends on vessel orientation relative to the imaging axis and cannot by itself distinguish arterial from venous flow. The current two-dimensional acquisition cannot capture out-of-plane cardiac motion and deformation, which may cause vessels to move outside the imaging plane. Within the imaging plane, the current rigid inter-cycle registration can compensate for global motion but cannot fully account for local nonrigid myocardial deformation, potentially affecting the spatial consistency of vascular features across repeated cardiac cycles.

To connect technical performance with physiological relevance, we evaluated PR-MMI in isolated beating hearts spanning a range of coronary flow levels. Significant associations between PR-MMI metrics and Langendorff coronary flow demonstrate its sensitivity to physiologically meaningful differences in microcirculatory function. Future work should evaluate PR-MMI in larger in vivo cohorts, closed-chest and transthoracic settings, and coronary microvascular disease models. Beyond comparing systolic and diastolic states, systematically evaluating multiple intermediate cardiac phases will provide a more comprehensive characterization of continuous microvascular flow dynamics across the cardiac cycle. In the future, comparison with contrast-enhanced ULM, histology, micro-CT, or invasive pressure–flow measurements could provide complementary structural and physiological validation of PR-MMI-derived microvascular metrics. Multispectral photoacoustic imaging of blood oxygenation could provide complementary functional information for differentiating arterial and venous vessels and help validate the physiological interpretation of PR-MMI direction-resolved microvascular flow imaging [28]. Extension of PR-MMI to three-dimensional ultrafast imaging [29-31] and vector-flow estimation [32,33] could enable volumetric characterization of myocardial microvascular morphology and multidirectional blood flow. Overall, PR-MMI provides a contrast-free, phase-resolved approach for imaging myocardial microvascular morphology and directional flow, enabling dynamic visualization across the cardiac cycle and providing a framework for investigating myocardial microvascular pathophysiology in the beating heart.

# Materials and Methods

## PR-MMI framework for phase-resolved myocardial microvascular imaging

We developed phase-resolved myocardial microvascular imaging (PR-MMI), a contrast-free ultrafast Doppler framework for visualizing myocardial microvascular morphology and flow dynamics across the cardiac cycle in beating hearts. As summarized in Fig. 6, the PR-MMI workflow comprises four principal stages: (i) ultrasound data acquisition, reconstruction, and cardiac-cycle identification; (ii) phase-matched data aggregation across cardiac cycles; (iii) microvascular signal extraction and inter-cycle motion correction; and (iv) power and color Doppler imaging and quantification of myocardial microvasculature. Detailed mathematical formulations are in Supplementary Note 1, with acquisition and processing parameters summarized in Supplementary table S2.

## Isolated-heart and in vivo animal preparation

All animal studies were approved by the Mayo Clinic Institutional Animal Care and Use Committee (IACUC; protocol no. A00007365-23). Male and female Yorkshire pigs weighing 35–50 kg were obtained from Manthei Hog Farm, LLC (Elk River, MN, USA). All experiments were performed by the same experienced operator to ensure technical consistency.

Pigs were first anesthetized, endotracheally intubated, and mechanically ventilated. A median sternotomy was performed, and the pericardium was opened to expose the heart. After systemic administration of heparin, a cardioplegia-delivery catheter was placed in the ascending aorta, and 1 L of autologous whole blood was collected for subsequent ex vivo perfusion. The ascending aorta was then cross-clamped, and 2 L of cold (4°C) histidine–tryptophan–ketoglutarate (HTK) solution was infused into the aortic root at 80 mmHg to induce cardiac arrest. The heart was subsequently excised, immersed in an HTK bath maintained at 8°C, and perfused through the aortic catheter with HTK solution at 8°C and 10 mmHg for 18 hours.

After 18 hours of preservation, the heart was retrieved and mounted on a Langendorff perfusion system (Radnoti, USA). The ascending aorta was cannulated, and the heart was reperfused retrogradely with the previously collected autologous whole blood. The perfusate temperature was maintained at 36.5°C to approximate physiological body temperature, and its pH was maintained at approximately 7.35. Coronary flow was monitored in L/min using the flowmeter system integrated into the Radnoti Langendorff apparatus. The instantaneous coronary flow reading at the beginning of each ultrasound acquisition was recorded as the corresponding perfusion-flow measurement, reflecting the prevailing coronary flow of each individual heart at the time of imaging. Ultrasound data were acquired directly from the beating heart during normothermic ex vivo reperfusion.

For the in vivo feasibility experiment, ultrasound imaging was performed in one of the nine animals before ex vivo preparation. After endotracheal intubation and initiation of mechanical ventilation, a median sternotomy was performed, and the pericardium was opened to provide direct acoustic access to the beating heart. Ultrasound data were acquired directly from the exposed in vivo heart without electrocardiographic (ECG) or respiratory gating. Each ultrasound acquisition lasted 4.8 seconds. No ultrasound contrast agent was administered during either the ex vivo or in vivo experiments. The ex vivo Langendorff and open-chest in vivo experimental configurations are illustrated in Supplementary Fig. S4. Animal characteristics, preservation conditions, and ex vivo physiological measurements are summarized in supplementary Table S1.

## Ultrafast ultrasound data acquisition and image reconstruction

Ultrafast ultrasound data were acquired using a Vantage 256 ultrasound research system (Verasonics Inc., Kirkland, WA, USA) equipped with a GE 9L-D linear-array transducer (GE HealthCare, Chicago, IL, USA). For ex vivo imaging, the primary imaging plane was SC. Additional acquisitions were obtained in the LAD and LV views. Six ultrasound plane waves with steering angles of −5°, −3°, −1°, +1°, +3°, and +5° were transmitted at a center frequency of 5.2 MHz. The pulse-repetition frequency (PRF) for individual plane-wave transmissions was 6,000 Hz, yielding a compounded frame rate of 1,000 Hz. A total of 4,800 compounded frames were continuously acquired over 4.8 s in each acquisition at an imaging depth of 35 mm, with a one-sided transmit voltage of 30 V. Raw radio-frequency (RF) channel data from each plane-wave transmission were first quadrature-demodulated at 5.2 MHz to obtain complex in-phase and quadrature (IQ) channel data. The channel IQ data were then reconstructed offline using delay-and-sum (DAS) beamforming with an assumed sound speed of 1580 m/s, uniform transmit apodization, and a depth-dependent rectangular receive aperture with an f-number of 1.5, yielding angle-specific beamformed IQ data. At this sound speed, the acoustic wavelength ($\lambda$) was approximately 0.3034 mm. The ex vivo datasets were reconstructed on a 462 × 384 Cartesian grid (axial × lateral), corresponding to axial and lateral sampling intervals of approximately 0.0758 mm ($0.25\lambda$) and 0.1147 mm ($0.38\lambda$), respectively.

For in vivo imaging, the transducer was positioned aligned parallel to the vessel to obtain a long-axis view of the LAD and underlying myocardium. Four plane waves with steering angles of −4.5°, −1.5°, +1.5°, and +4.5° were transmitted at a center frequency of 6.9 MHz. The PRF for individual plane-wave transmissions was 6,000 Hz, yielding a compounded frame rate of 1,500 Hz. A total of 7,200 compounded frames were acquired over 4.8 s in one acquisition at an imaging depth of 25 mm, with the same transmit voltage of 30 V. Raw RF channel data from each plane-wave transmission were first quadrature-demodulated at 6.9 MHz to obtain complex IQ channel data and were then reconstructed using the same angle-specific DAS beamforming procedure, sound-speed assumption, transmit apodization, and receive-aperture configuration as for the ex vivo data. The corresponding acoustic wavelength ($\lambda$) was approximately 0.2290 mm. The in vivo datasets were reconstructed on a 440 × 384 Cartesian grid, with axial and lateral sampling intervals of approximately 0.0569 mm ($0.25\lambda$) and 0.1147 mm ($0.50\lambda$), respectively. Detailed acquisition, beamforming, and reconstruction parameters for the ex vivo and in vivo experiments are summarized in Supplementary table S2.

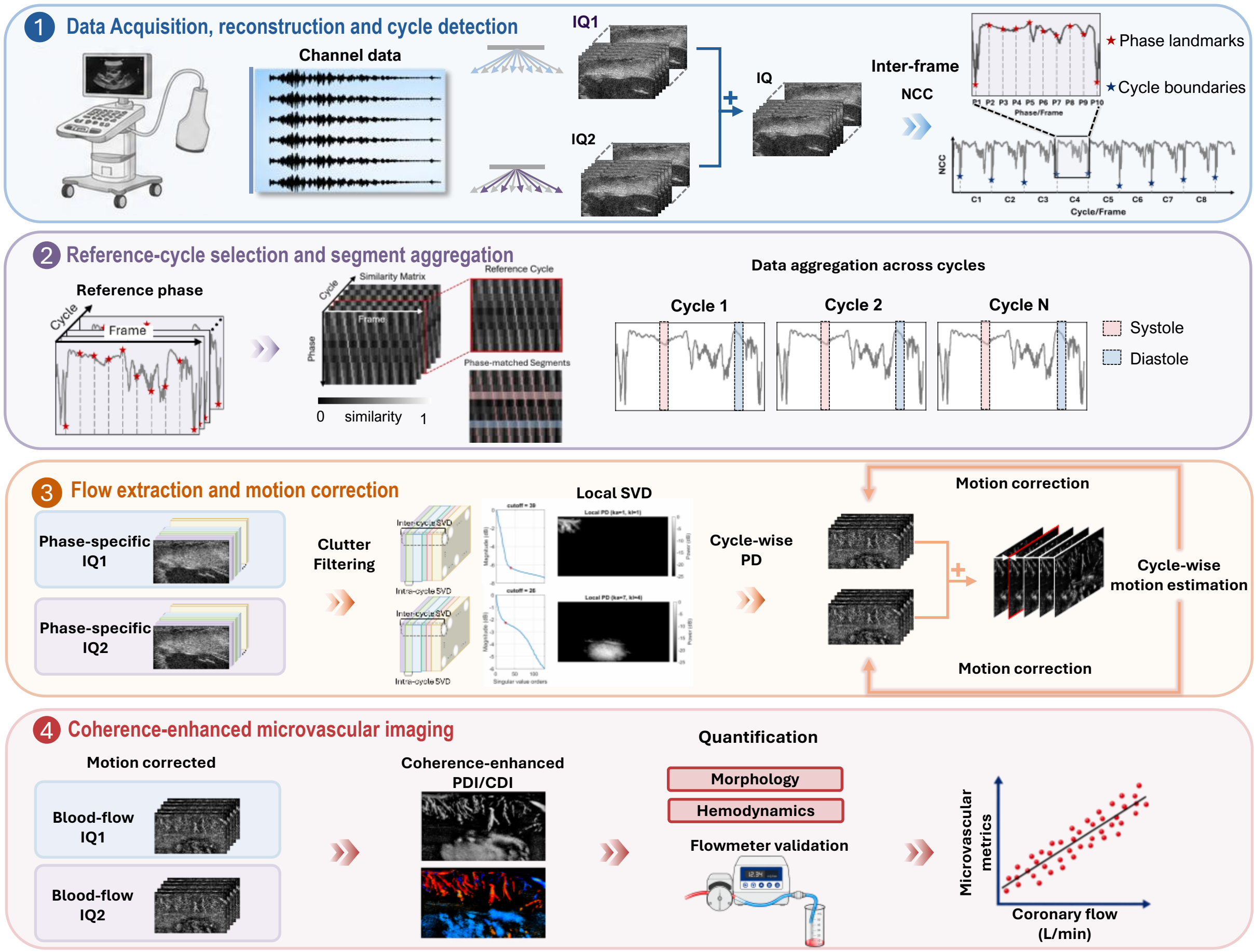

**Fig. 6. Overview of the phase-resolved myocardial microvascular imaging workflow.** PR-MMI comprises four principal stages. (1) Ultrafast ultrasound data are reconstructed into two complementary angular-subset IQ datasets, and cardiac motion is used to identify cardiac cycles and phases. (2) A reference cardiac cycle is selected, and frames corresponding to the same cardiac phase are combined across cycles to form longer IQ ensembles. (3) Blood-flow signals are extracted using SVD-based clutter filtering, followed by rigid motion correction across cardiac cycles. (4) The motion-corrected signals are used to generate power Doppler imaging (PDI) and color Doppler imaging (CDI), from which myocardial microvascular metrics are quantified and compared with independently measured Langendorff coronary flow.

Following angle-specific DAS beamforming, the beamformed IQ data were divided according to the plane-wave transmission angles and coherently compounded within two complementary, temporally interleaved angular subsets. For the ex vivo acquisitions, IQ1 comprised the odd-indexed steering angles (−5°, −1°, and +3°), whereas IQ2 comprised the even-indexed steering angles (−3°, +1°, and +5°). For the in vivo acquisition, IQ1 comprised −4.5° and +1.5°, whereas IQ2 comprised −1.5° and +4.5°. The resulting paired angular-subset IQ data were processed independently through the PR-MMI pipeline and subsequently combined during coherence-enhanced Doppler reconstruction.

## Cardiac-cycle identification

Cardiac cycles were derived directly from the motion trace of ultrasound images without ECG input [5]. The complementary angular subsets were first combined to form full-angle compounded IQ data. To reduce the influence of intracavitary blood-flow signals on image-based cardiac-cycle identification, SVD was applied to the full-angle IQ data. The leading singular components, which were assumed to be dominated by cardiac tissue signals, were retained using a cutoff corresponding to 1% of the total frame number (48 components for ex vivo imaging and 72 components for in vivo imaging). These components were used to reconstruct tissue-dominated IQ data, from which the envelope was extracted for subsequent processing.

Cardiac motion results in periodic variations in the similarity between consecutive tissue-dominated B-mode images [34]. To quantify these variations, NCC was calculated between each pair of consecutive frames, hereafter referred to as inter-frame NCC. Recurrent minima in the inter-frame NCC curve were identified as cardiac-cycle boundaries [5] and are indicated by blue stars in Step 1 of Fig. 6.

Each interval between two consecutive cardiac-cycle boundaries was treated as one cardiac cycle. For phase-resolved dynamic reconstructions, 50 approximately equally spaced phase landmarks were defined over each complete cardiac cycle (red stars in Step 1 of Fig. 6). For the cohort-level systolic–diastolic comparisons, representative systolic and diastolic phases were selected for each heart by a physician experienced in cardiac ultrasound, based on ventricular-cavity size and temporal stability on the M-mode images. The representative systolic and diastolic phases are indicated by red and blue stars, respectively, in Fig. 1B.

## Phase-matched data aggregation across repeated cardiac cycles

As illustrated in Step 2 of Fig. 6, each detected cardiac cycle was evaluated as a candidate reference because cardiac motion and imaging plane could vary between cycles. For each candidate cycle, NCC was computed between its phase landmarks and all frames in the acquisition, yielding a phase-to-frame similarity matrix. Reference-cycle quality was quantified by the number of NCC values exceeding 0.85, and the cycle with the highest count was selected as the reference cycle. For each phase landmark in the selected reference cycle, the corresponding NCC profile across all frames was retrieved from the precomputed similarity matrix. Within each cardiac cycle, the frame with the highest NCC was identified, and a candidate window extending up to 80 frames on either side of this local maximum was evaluated within the cycle boundaries. Frames satisfying the adaptive similarity criterion described in Supplementary Note 1 were grouped into contiguous runs, and the run containing the local NCC maximum was retained as the phase-matched segment. Segments containing fewer than 10 frames were excluded, whereas segments longer than 25 frames were cropped to 25 frames. For each phase landmark, the same selected frame indices were applied to the two beamformed angular-subset IQ datasets, which were then aggregated separately across cardiac cycles before SVD-based clutter filtering.

By limiting the number of frames contributed by each cardiac cycle while aggregating phase-matched segments across cycles, this strategy preserved cardiac-phase specificity while increasing the ensemble size available for clutter filtering. For the phase-resolved reconstructions, 50 phase landmarks were defined across each cardiac cycle, corresponding to a nominal phase spacing of approximately 2% of the cardiac cycle. For the representative datasets shown in Figs. 1 and 2, this corresponded to approximately 12.1 ms at 99 beats/min ex vivo and 10.9 ms at 110 beats/min in vivo. Within each heartbeat, retained phase-matched segments contained 10–25 frames, corresponding to 10–25 ms ex vivo and 6.7–16.7 ms in vivo at compounded frame rates of 1,000 and 1,500 Hz, respectively.

## Microvascular signal extraction and inter-cycle motion correction

As illustrated in Step 3 of Fig. 6, clutter filtering was performed independently for the two angular subsets using local SVD. Local SVD was used to reduce the influence of strong intracavitary flow on the extraction of weak myocardial microvascular flow [20,35,36]. Phase-matched data aggregated across cardiac cycles were used to form a longer data ensemble for SVD, providing more temporal samples for the separation and detection of weak, slow blood-flow signals [37,38]. In detail, local SVD was implemented using 64 overlapping Gaussian-weighted spatial windows arranged on an 8 × 8 grid. Within each window, the cutoff between tissue and blood flow was automatically determined from the local singular-value decay profile [20], and the retained components were combined across overlapping windows to extract the blood flow signals.

For each cardiac phase, a separate power Doppler (PD) image was reconstructed for each cardiac cycle from the extracted blood-flow signals. The PD image from the corresponding phase of the previously selected reference cycle was used as the registration reference, and the PD images from the other cycles were rigidly registered to it [39-41]. For each cardiac cycle, a single rigid transformation estimated from the PD image was applied uniformly to all corresponding frames of the complex blood-flow IQ1 and IQ2 signals, as shown in Step 3 of Fig. 6.

## **Coherence-enhanced power and color Doppler imaging**

As illustrated in Step 4 of Fig. 6, the motion-corrected blood-flow IQ1 and IQ2 signals were combined to generate PD image and color Doppler (CD) image. For PDI, the zero-lag cross-correlation between IQ1 and IQ2 was integrated over time and weighted by their normalized inter-angle coherence to enhance consistent flow signals while suppressing incoherent clutter and noise [22]. The resulting coherence-enhanced PD image was normalized to its maximum and log-compressed for visualization.

For CDI, blood-flow velocity was estimated from the motion-corrected blood-flow signals using lag-one autocorrelation [42], calculated only between adjacent frames from the same cardiac cycle and combined across cycles. A threshold-based mask derived from the coherence-enhanced PD image was applied so that CD image was displayed only in regions with sufficient flow signal. Positive and negative velocities denoted flow toward and away from the transducer, respectively. In the myocardial wall analyzed in the present imaging orientation, these directions corresponded predominantly to flow from the endocardium toward the epicardium and from the epicardium toward the endocardium, respectively.

## Myocardial microvascular quantification

Myocardial microvasculature was quantified using the workflow illustrated in Fig. 7. Myocardial ROIs were manually delineated on the B-mode images to include the myocardial wall while excluding the ventricular cavity and extracardiac tissue (Fig. 7A). ROIs were manually delineated by an experienced clinician with expertise in cardiac ultrasound, who was blinded to the experimental conditions. For the phase-resolved analyses, the myocardial ROI was independently delineated at each reconstructed cardiac phase. For cohort-level comparisons, ROIs were delineated separately on the corresponding systolic and diastolic images.

Vascular masks were generated using a thresholding procedure based on the inter-angle coherence between the two angular subsets, with low-coherence regions (coherence $< 0.4$) defining the noise mask (Fig. 7B). The noise level was estimated from the power intensity within the noise mask, and a threshold 5 dB above this level was applied to the PD image. Pixels exceeding this threshold within the myocardial ROI were classified as vascular pixels to generate an initial vascular mask, after which 8-connected components containing fewer than 10 pixels were removed to obtain the final vascular mask.

The vascular mask was combined with the CDI velocity map to derive morphological and hemodynamic metrics of the myocardial vasculature (Fig. 7C). The quantitative analysis included three morphological metrics, vessel density (VD), vessel length density (VLD), and branch-point density (BPD), and two hemodynamic metrics, mean flow speed (MeanV) and perfusion index (PI). Direction-resolved VD, MeanV, and PI were additionally calculated for positive and negative flow components according to the sign of the CDI velocity.

VD was calculated as the vascular area divided by the myocardial ROI area and was expressed as a percentage

$$VD = \frac{A_{\text{vessel}}}{A_{\text{tissue}}} \times 100\%$$

where $A_{\text{vessel}}$ is the area occupied by detected vascular pixels and $A_{\text{tissue}}$ is the myocardial ROI area.

The vascular mask was reduced to a one-pixel-wide skeleton, after which branches shorter than 2 pixels were removed. Skeleton length $L_{skel}$ was estimated by multiplying the number of skeleton pixels by the mean axial and lateral image-grid spacing. VLD was calculated as

$$VLD = \frac{L_{skel}}{A_{\text{tissue}}} (mm/mm^2)$$

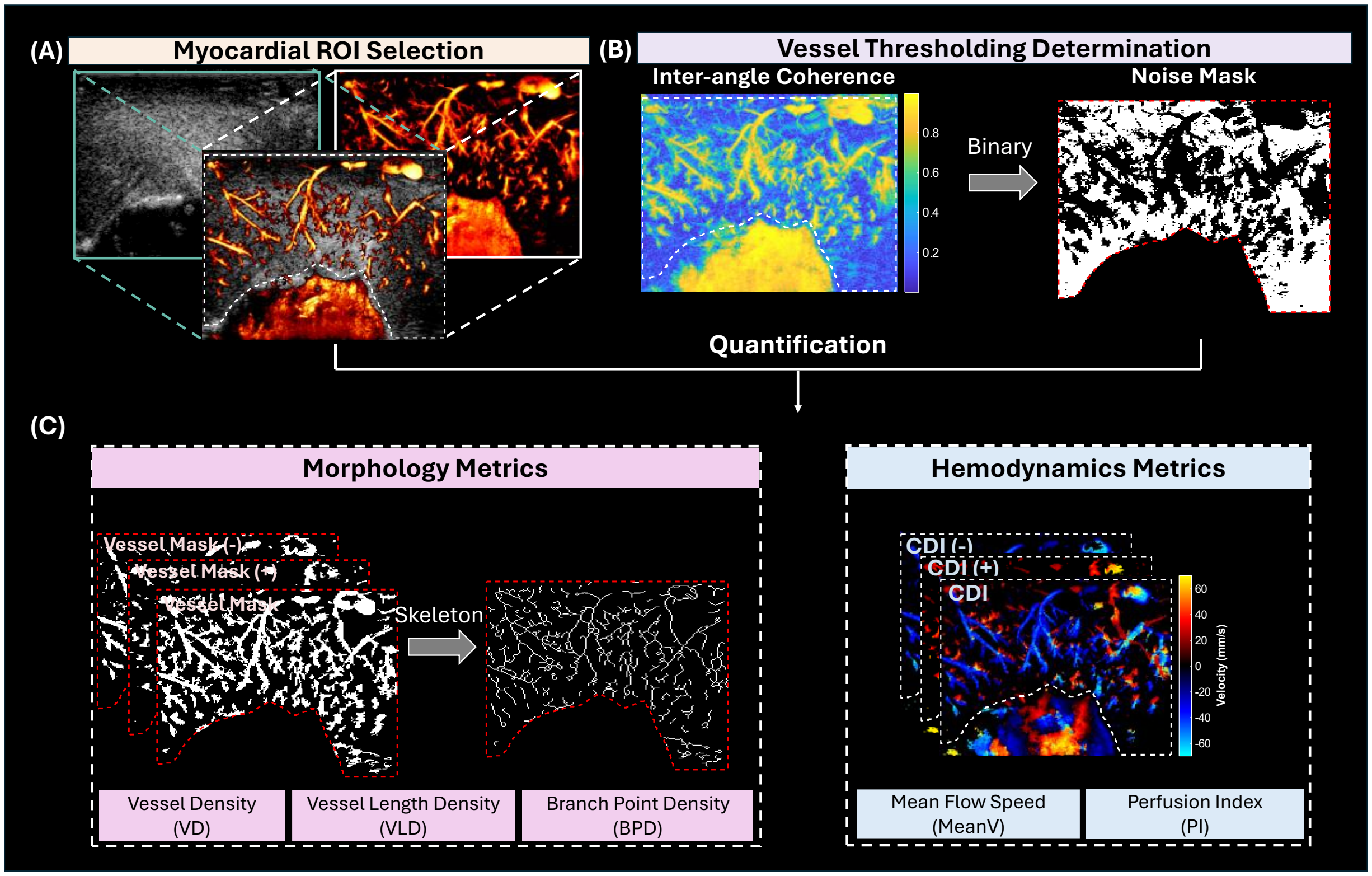

**Fig. 7. Quantification of myocardial microvascular features.** **(A)** Myocardial ROI selection on co-registered B-mode and PR-MMI images, excluding the ventricular cavity and extracardiac tissue. **(B)** Inter-angle coherence–based noise estimation and adaptive PDI thresholding for vascular-mask generation. **(C)** Feature extraction from the vascular mask, skeleton, and CDI velocity map to derive morphological metrics [vessel density (VD), vessel length density (VLD) and branch-point density (BPD)], and hemodynamic metrics [perfusion index (PI) and mean flow speed (MeanV)]. Positive- and negative-direction VD, PI, and MeanV were calculated from the corresponding axial-flow components. Positive and negative directions denote flow relative to the transducer.

where $L_{skel}$ is the estimated skeleton length in millimeters. Branch points were identified from the skeletonized vascular mask using morphological branch-point detection. BPD was calculated as

$$BPD = \frac{N_{branch\ point}}{A_{\text{tissue}}} (number/mm^2)$$

where $N_{branch\ point}$ is the number of detected skeleton branch points. MeanV was calculated as the mean magnitude of the axial blood-flow velocity over vascular pixels within the myocardial ROI:

$$MeanV = \frac{1}{|\Omega_{RV}|} \sum_{r \in \Omega_{RV}} |v(r)| \ (mm/s)$$

where $\Omega_{RV}$ denotes the set of vascular pixels within the myocardial ROI with valid CDI estimates and $v(r)$ is the velocity at pixel $r$. For direction-resolved analysis, vascular pixels were first separated according to the sign of the velocity, and MeanV+ and MeanV− were then calculated as the mean absolute velocity within the positive- and negative-direction components, respectively. PI was calculated as the product of VD and MeanV:

$$PI = MeanV \cdot \frac{VD}{100} \ (mm/s)$$

For the phase-resolved analyses, the metrics were calculated at each reconstructed cardiac phase to characterize temporal variations throughout the cardiac cycle.

## Statistical analysis

Statistical analyses were performed in MATLAB R2023a (MathWorks, Natick, MA, USA). Continuous variables were summarized as mean ± SD. All statistical tests were two-sided, with $P < 0.05$ considered statistically significant.

Systolic and diastolic measurements obtained from the same heart were compared using two-sided exact Wilcoxon signed-rank tests. Separately, associations between PR-MMI metrics and flowmeter-recorded Langendorff coronary flow were assessed at representative systolic and diastolic phases using Pearson correlation. The SC view served as the primary analysis, while corresponding analyses of the LAD and LV views were performed using the same procedure and are reported in Supplementary Fig. S2 and Tables S4-5. Pearson correlation coefficients $r$, $P$ values, and sample sizes were reported, and linear regression lines with 95% confidence bands were shown for visualization.

Short-term repeatability was assessed in the nine ex vivo hearts using two consecutive SC-view acquisitions obtained without intentional transducer repositioning. For each acquisition, a representative diastolic phase was manually selected based on the M-mode image, and the same myocardial ROI was used for quantitative comparison. Repeatability was quantified using a two-way mixed-effects, absolute-agreement, single-measure intraclass correlation coefficient [ICC(A,1)] [43-45], with 95% confidence intervals.

The ablation experiment was performed in one representative ex vivo heart at one systolic phase and one diastolic phase using five corresponding measurement locations that were kept identical across processing configurations. Vessel signal, background noise, and intensity profiles at these locations were used to calculate CNR, background noise power, and FWHM. Detailed definitions and measurement procedures are provided in Supplementary Note 2.

# Acknowledgments

**Funding:**
Research reported in this publication was supported by the National Institute of Diabetes and Digestive and Kidney Diseases under Award Number R01DK145458 and by the National Heart, Lung, and Blood Institute under Award Numbers R01HL166140 and R01HL164416. The content is solely the responsibility of the authors and does not necessarily represent the official views of the National Institutes of Health.

**Author contributions:**
Conceptualization: L.H., S.L., and C.H. Methodology: L.H., S.C., and C.H. Investigation: L.H., S.L., J.Y., T.W., J.Z., U.-W.L., R.D., Y.Z., K.J., I.L.L., S.C., P.T., and C.H. Software: L.H. Formal analysis: L.H. and S.L. Visualization: L.H. Resources: S.C., P.T., and C.H. Supervision: P.T. and C.H. Writing—original draft: L.H. and S.L. Writing—review and editing: All authors.

**Competing interests:**
The Mayo Clinic and some of the authors have intellectual property rights (including pending patent applications and issued patents) and potential financial interests related to the technologies described in this study.

**Data and materials availability:**
The data and code supporting the findings of this study are available from the corresponding authors upon reasonable request.

**Supplementary Materials:**

Supplementary materials and videos accompanying this preprint are available on Zenodo at https://doi.org/10.5281/zenodo.24986172.